\documentclass[letterpaper]{article} 
\usepackage{aaai2027}  
\usepackage[hyphens]{url}  
\usepackage{graphicx} 
\usepackage{natbib}  
\usepackage{caption} 
\usepackage{algorithm}
\usepackage{algorithmic}

\usepackage{newfloat}
\usepackage{listings}
\DeclareCaptionStyle{ruled}{labelfont=normalfont,labelsep=colon,strut=off} 
\floatstyle{ruled}
\newfloat{listing}{tb}{lst}{}
\floatname{listing}{Listing}

\usepackage{booktabs}

\usepackage{multirow}
\usepackage{amsmath}
\usepackage{amssymb}

\title{Data-Free Backdoor Attack against Split Learning}
\author{
    Xuewen Zhang\textsuperscript{\rm 1,\rm 2},
    Yinbo Yu\textsuperscript{\rm 2,\rm 3}\corresponding,
    Xuan Wang\textsuperscript{\rm 2},
    Daoqiang Zhang\textsuperscript{\rm 2}\corresponding
}
\affiliations{
    \textsuperscript{\rm 1}College of Computer Science and Technology, Nanjing University of Aeronautics and Astronautics, Nanjing 211106, China\\
    \textsuperscript{\rm 2}Key Laboratory of Brain-Machine Intelligence Technology, Ministry of Education, College of Artificial Intelligence, Nanjing University of Aeronautics and Astronautics, Nanjing 211106, China\\
    \textsuperscript{\rm 3}Shenzhen Research Institute of Northwestern Polytechnical University, Shenzhen 518057, China\\

    zhangxuewen@nuaa.edu.cn,
    yinboyu@nuaa.edu.cn,
    sx2524022@nuaa.edu.cn,
    dqzhang@nuaa.edu.cn
}

\begin{document}

\maketitle

\begin{abstract}
Split learning enables privacy-preserving collaborative training by partitioning a neural network between clients holding private data and a computationally powerful server. However, this architecture also introduces server-side backdoor threats. Existing attacks typically rely on auxiliary data assumed to follow a distribution similar to that of the clients’ private data. This assumption is often impractical, as a malicious server may have no prior knowledge of the private distribution, while domain mismatch can substantially degrade attack effectiveness.
To address this limitation, we propose Black-box Latent-shift Analysis for Data-free backdoor Exploitation (BLADE), a data-free server-side backdoor attack against split learning.
BLADE queries the trained client model as a black-box encoder and analyzes the returned smashed features to estimate the latent effect induced by an input-space trigger. It then distills this effect into a compact trigger signature and embeds a corresponding backdoor path into the server-side model through class-distributed latent poisoning. This enables a stable association between the trigger and an attacker-specified target class without accessing auxiliary samples or client model parameters. Under the default ResNet-18 and checkerboard-trigger setting, BLADE achieves 100\% ASR on CIFAR-10, CIFAR-100, PathMNIST, and GTSRB and 99.79\% on Tiny ImageNet while largely preserving clean accuracy. Notably, with as few as four black-box queries, it still achieves 100\% ASR on CIFAR-10 with a clean-accuracy decrease of less than one percentage point. These results reveal a previously underexplored security risk in split learning and demonstrate that a malicious server can still perform backdoor attacks even in the absence of any data.
\end{abstract}

\begin{links}
    \link{Code}{https://github.com/xwzhangis/BLADE}
\end{links}

\newcommand{\method}{BLADE}
\newcommand{\client}{C_{\theta}}
\newcommand{\server}{S_{\phi}}
\newcommand{\signature}{\delta_{\tau}}

\section{Introduction}
\begin{figure*}[t]
   \centering
   \includegraphics[width=0.98\textwidth]{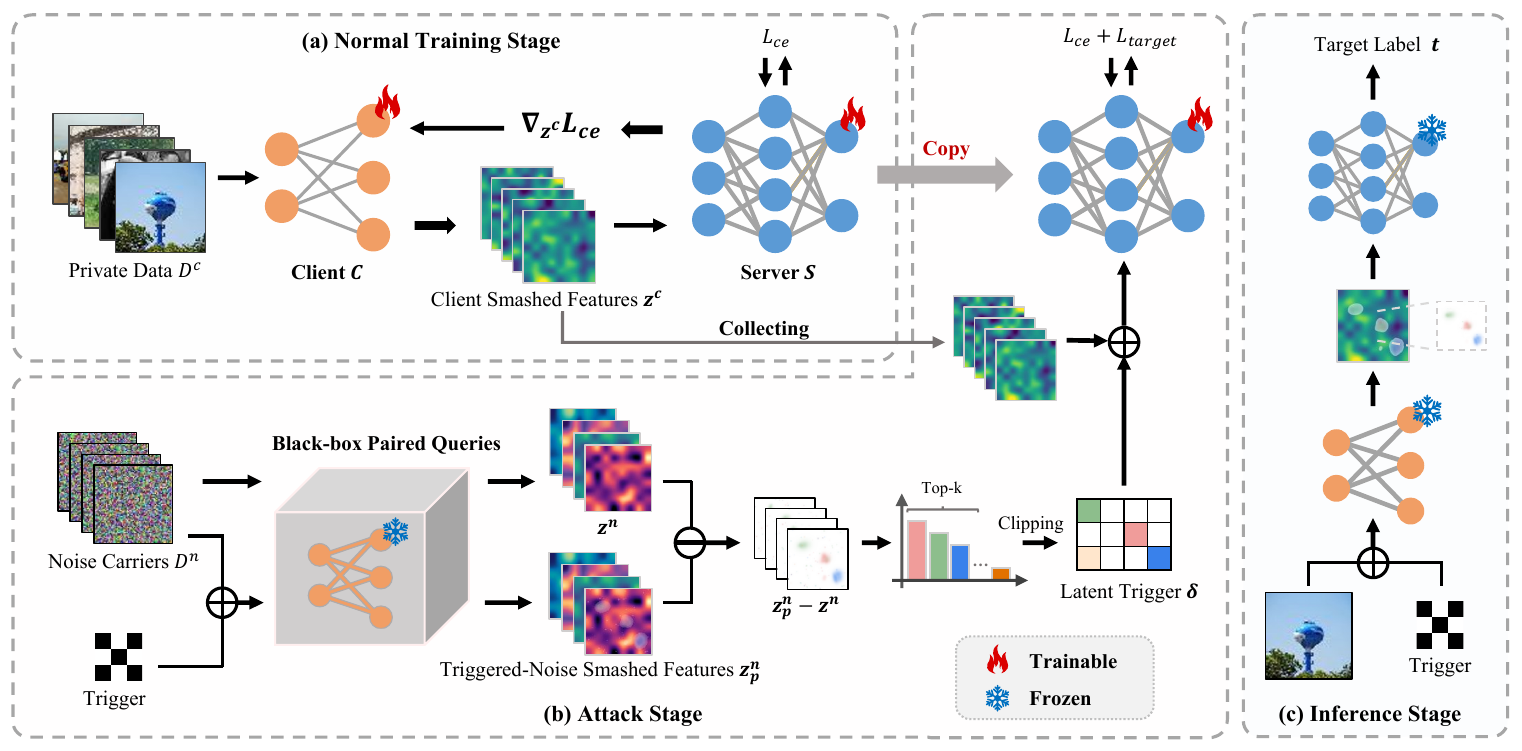}
   \caption{Overview of \method{}. (a) Benign SL training produces the clean
   model and a cache of legitimately observed smashed features. (b) After the
   client is frozen, paired synthetic queries reveal a stable trigger-induced
   latent signature, which is used to fine-tune only the server.
   (c) At inference, the input trigger activates the learned latent association.}
   \label{fig:overview}
 \end{figure*}

The growing demand for data privacy has promoted distributed learning paradigms, including federated learning (FL)~\cite{mcmahan2017communication,yang2023federated}, split learning (SL)~\cite{gupta2018distributed}, or their combinations~\cite {thapa2022splitfed, han2024convergence}. Among them, SL is particularly suitable for resource-constrained, privacy-sensitive, and heterogeneous environments because it delegates substantial computation to the server~\cite{abuadbba2020can, wang2023privacy}.
Specifically, SL partitions a neural network at a predefined cut layer into client- and server-side sub-networks~\cite{vepakomma2018split}.
As illustrated in Fig.~\ref{fig:overview}(a), the client processes private inputs locally and sends only intermediate representations, or \textit{smashed features}, to the server, which completes the forward computation and returns cut-layer gradients for client-side optimization. Since raw data remain local, SL is commonly regarded as a privacy-preserving collaborative learning paradigm.

Nevertheless, hiding raw inputs does not make the split protocol inherently trustworthy~\cite{zhu2019deep,geiping2020inverting,bagdasaryan2020backdoor,fang2023vulnerability}. The server observes the representation stream, controls the downstream decision function, and may deviate from the prescribed optimization~\cite{pasquini2021tiger,erdogan2022unsplit}, creating a subtle server-side backdoor threat~\cite{yu2024chronic,xi2025ibas}. Unlike conventional end-to-end attacks, where an adversary can directly poison trigger-label pairs~\cite{gu2017badnets, yu2026behaviorguard, li2025backdoorllm}, a malicious SL server neither observes private inputs nor controls the client. It must therefore associate an input-space trigger with a server-observable latent pattern, \textit{i.e.}, an \textit{input-to-latent bridge}. Consequently, the key challenge is how to construct a transferable trigger-responsive representation without access to client data samples for server-side backdoor implantation.


Existing backdoor attacks typically rely on surrogate client models or trigger embeddings~\cite{tajalli2023feasibility,yu2023backdoor,yu2024chronic,pu2024dullahan, xi2025ibas}. They commonly require an auxiliary dataset to train the surrogate or estimate the trigger-induced latent representation. This requirement appears reasonable on public benchmarks, where a similar-domain dataset is often readily available. In realistic SL deployments, however, the server may lack data representative of the client’s private distribution. Even seemingly relevant public datasets can exhibit substantial domain shifts, causing surrogate models to misestimate trigger-induced latent representations and thereby reducing backdoor transferability.

This limitation prompts us to revisit the practical conditions under which a backdoor attack against SL can be exercised. An input-triggered backdoor is only actionable if the deployed SL system allows triggered inputs to pass through the client encoder and forwards the resulting latent representations to the server. In practice, limited post-training query access to the frozen client is plausible in routine deployments, e.g., during pre-deployment validation or diagnostic checks, periodic performance monitoring, or through authorized split-inference interfaces. Such access does not require exposing client parameters or private training data. This makes it possible to use the same inference path for both construction and activation: instead of approximating the client with semantic auxiliary data or manipulating collaborative training, the malicious server can probe the trained client as a black-box latent encoder using a limited number of chosen inputs.

Black-box access alone, however, does not establish the input-to-latent bridge, as smashed features remain highly input-dependent. Therefore, the key challenge is shifted to isolating a trigger-specific structure that persists across black-box queries.
We observe that, despite substantial variation among individual representations, applying the same trigger can introduce a shared \textit{directional component} in latent space.
This trigger-consistent direction provides the missing input-to-latent bridge and enables the server to construct a corresponding backdoor path.

Based on this observation, we propose \method{} (\textbf{B}lack-box \textbf{L}atent-shift \textbf{A}nalysis for \textbf{D}ata-free backdoor \textbf{E}xploitation), a data-free, post-training server-side backdoor attack against SL. \method{} queries the frozen client with pairs of noise carriers and their trigger-bearing counterparts. From the resulting smashed features, it estimates the shared trigger-induced displacement and retains only the coordinates that exhibit consistently strong and stable changes across carriers, yielding a sparse latent backdoor signature. To implant the backdoor, \method{} fine-tunes only the original server-side model using cached benign smashed features, a small fraction of which are modified by the extracted signature and assigned the attacker-chosen target label. 
As summarized in Table~\ref{tab:attack_assumptions}, compared with existing attacks, \method{} does not rely on auxiliary datasets, surrogate models, knowledge of the client-side architecture, or training-time manipulation.

\begin{table}[t]
    \centering
    \footnotesize

    \setlength{\tabcolsep}{3pt}
    \resizebox{\columnwidth}{!}{
    \begin{tabular}{@{}lcccc@{}}
        \toprule
        \textbf{Method}
        & \shortstack{\textbf{Sem. aux.}\\\textbf{data}}
        & \shortstack{\textbf{Aux.}\\\textbf{model}}
        & \shortstack{\textbf{Training-time}\\\textbf{manipulation}}
        & \shortstack{\textbf{Client}\\\textbf{arch.}} \\
        \midrule
        \cite{tajalli2023feasibility}
        & $\checkmark$ & $\checkmark$ & $\checkmark$ & $\checkmark$ \\
        \cite{yu2023backdoor}
        & $\checkmark$ & $\checkmark$ & $\checkmark$ & $\times$ \\
        \cite{yu2026sfi}
        & $\checkmark$ & $\checkmark$ & $\checkmark$ & $\times$ \\
        \cite{xi2025ibas}
        & $\checkmark$ & $\checkmark$ & $\checkmark$ & $\times$ \\
        \midrule
        \textbf{\method{} (Ours)}
        & $\times$ & $\times$ & $\times$ & $\times$ \\
        \bottomrule
    \end{tabular}}
    \caption{Comparison of representative server-side backdoor attacks in
    split learning. $\checkmark$/$\times$ indicates that the corresponding
    resource, knowledge, or operation is/is not required. ``Sem. aux. data''
    denotes a semantic input-space auxiliary dataset, and ``Client arch.''
    denotes knowledge of the client-side model architecture.}
    \label{tab:attack_assumptions}
\end{table}

Our contributions are as follows:
\begin{itemize}
    \item We formulate a data-free post-training server-side backdoor setting for SL, where the trained client is frozen and available only through black-box queries.

    \item We introduce latent backdoor signature extraction for server-side-only backdoor implantation, which recovers the stable component of trigger-induced displacement using paired noise carrier queries.
    

    \item We conduct extensive experiments on different datasets, architectures, split positions, and trigger settings to evaluate attack effectiveness and trigger transferability.
\end{itemize}

\section{Related Work and Motivation}

\begin{table}[t]
\centering
\begin{tabular}{@{}lccc@{}}
\toprule
Setting & Base Acc. & BA & ASR \\
\midrule
Same-domain & 93.27 & 88.01 & 82.52 \\
Far-domain  & 95.50 & 79.19 & 4.11 \\
\bottomrule
\end{tabular}
\caption{Effect of auxiliary-data domain mismatch. Same-domain uses
CIFAR-10~\cite{krizhevsky2009cifar} as both the private and auxiliary datasets, whereas far-domain
uses OrganAMNIST~\cite{yang2023medmnist} as the private dataset and CIFAR-10 as the auxiliary
dataset.}
\label{tab:domain_mismatch}
\end{table}

\textbf{Split learning and its attack surface.}
SL was introduced to distribute a neural network without transferring raw client data or the complete model~\cite{vepakomma2018split}.  At each training step, the cut-layer activation and its gradient cross the client--server boundary.  Subsequent work showed that these messages expose a richer attack surface than the raw-data locality argument suggests.  A malicious server can hijack training to facilitate reconstruction~\cite{pasquini2021tiger}, while a semi-honest server can perform data-oblivious model inversion, model stealing, and label inference~\cite{erdogan2022unsplit}.  PCAT further demonstrates functionality and data stealing when the client architecture is unknown and more complex~\cite{gao2023pcat}.  These studies focus primarily on confidentiality.  We instead study model integrity: whether the downstream server can be made selectively malicious without changing the frozen client.

\textbf{Server-side backdoors in split learning.} Backdoor attacks associate an attacker-defined trigger with malicious behavior while preserving clean accuracy~\cite{li2023poisoning,feng2025sadba,wang2025attention}. BadNets established the standard input-poisoning paradigm~\cite{gu2017badnets}. In SL, however, the server observes smashed features $z$ rather than raw inputs $x$ and cannot directly determine the latent representation induced by an input trigger. Existing methods bridge this gap using auxiliary data, surrogate models, or training-time manipulation. Tajalli et al.\ use a surrogate client or autoencoder to poison smashed data and gradients~\cite{tajalli2023feasibility}. Yu et al.\ steer the client toward a backdoored shadow model~\cite{yu2023backdoor}, while SFI develops a three-stage training-time framework~\cite{yu2026sfi}. Dullahan supports post-training injection in without-label-sharing SL but requires a surrogate model, trigger embedding, and target anchor~\cite{pu2024dullahan}; Backspin instead develops a smashed-data-based framework~\cite{hu2026backspin}. In contrast, \method{} isolates carrier-invariant trigger displacement through paired non-semantic queries, requiring neither semantic auxiliary data nor a surrogate client while leaving the trained client and deployed architecture unchanged.

\subsection{Motivation}

Existing auxiliary-data-based attacks assume that auxiliary samples resemble the client's private data and therefore produce useful smashed features. However, such domain-matched data may be unavailable in practice. To examine this dependence, we evaluate SFI~\cite{yu2026sfi} under different domain settings. As shown in Table~\ref{tab:domain_mismatch}, its ASR drops from 82.52\% in the same-domain setting to 4.11\% in the far-domain setting. This degradation motivates us to infer the latent effect of the trigger without relying on semantic similarity between auxiliary and private data.

We motivate \method{} by separating two effects that are entangled in triggered samples. The first is the semantic content of the carrier image. The second is the perturbation induced by the trigger itself. Auxiliary-data-based attacks implicitly rely on the first effect: the carrier image should resemble the client's private data so that its smashed feature lies in a useful region. In contrast, our goal is to isolate the second effect. If the same
trigger is attached to many different carriers, their carrier-dependent
components may vary, whereas part of the trigger-dependent component may
remain aligned after the client transformation.

Formally, for a non-semantic carrier $n_i$ and a trigger transformation
$T(\cdot)$, the frozen client produces a clean smashed feature
$z_i^{n}=C_{\theta}(n_i)$ and its triggered counterpart
$z_{p,i}^{n}=C_{\theta}(T(n_i))$. Their difference is
\begin{equation}
    \Delta_i = z_{p,i}^{n} - z_i^{n}.
\end{equation}
Each $\Delta_i$ contains both carrier-specific variation and trigger-induced
signal. The carrier-specific components are expected to vary across carriers,
whereas the trigger-induced component is repeatedly introduced because the
same trigger is applied. Consequently, the stable overlap among
$\{\Delta_i\}_{i=1}^{N}$ provides a way to estimate an input-trigger-induced
latent direction without approximating the client data distribution.

This viewpoint leads to the central design principle of \method{}: random
carriers are used only as probes, rather than as substitutes for private data.
The attacker does not require a carrier to resemble a real private sample.
Instead, it identifies the latent coordinates that consistently change when
the same trigger is applied. Once this sparse and stable latent displacement
is extracted, the server can associate it with the target label by modifying
a small fraction of cached benign smashed features.

\section{Methodology}

\subsection{Threat Model}

\textbf{System model.}
We study the standard label-sharing SL architecture.
The private training set
$\mathcal{D}^{c}=\{(x_i,y_i)\}_{i=1}^{M}$ resides at the client.
The model is split into a client encoder $\client$ and a server classifier
$\server$. We denote the client's clean-data distribution by $P_c$, from which
the samples in $\mathcal{D}^{c}$ are drawn. During benign training, the server receives
$z_i^c=\client(x_i)$ and $y_i$, computes
\begin{equation}
    \mathcal{L}_{\mathrm{task}}
=
\mathrm{CE}(\server(z_i^c),y_i),
\end{equation}
and returns $\nabla_{z_i}\mathcal{L}_{\mathrm{task}}$.
The client and server are initially trained according to this honest protocol.
The server may retain smashed feature--label pairs that it legitimately
observes during the final benign epoch(s).  Once benign training finishes,
$\theta$ is frozen.

\textbf{Adversarial capabilities.}
The adversary controls $\phi$ and the server-side optimizer after benign
training.  It knows the input tensor shape and preprocessing needed to submit a
valid request, chooses a patch trigger $\tau$ and target class $t$, and can
obtain $\client(q)$ for a limited number of chosen queries $q$ through the
deployed split-inference path.  The returned cut-layer tensor is the only client
output used by the attack.  The adversary does \emph{not} know $\theta$, inspect
client activations before the cut, update the client, or access any raw sample
from $\mathcal{D}^{c}$.  It owns no semantic auxiliary dataset drawn from
$P_c$ or a related domain and trains no surrogate client. Queries are made only during an offline calibration stage; the deployed attack requires no further probing.

\textbf{Adversarial goal.}
Let $F_{\theta,\phi}(x)=\server(\client(x))$ and $T_{\tau}$ stamp the
trigger.  The adversary seeks parameters $\phi^{\mathrm{bd}}$ satisfying
\begin{align}
    F_{\theta,\phi^{\mathrm{bd}}}(x) &\approx
    F_{\theta,\phi}(x),
    && x\sim P_c, \label{eq:goal_clean}\\
    \arg\max_k
    F_{\theta,\phi^{\mathrm{bd}}}(T_{\tau}(x))_k &= t,
    && x\sim P_c,\; y\neq t. \label{eq:goal_bd}
\end{align}
Equation~\eqref{eq:goal_clean} captures utility preservation, whereas
Equation~\eqref{eq:goal_bd} defines the targeted all-to-one backdoor objective.

\subsection{Method Overview}

Fig.~\ref{fig:overview} presents \method{} in three stages.
In the first stage, the client and server complete ordinary SL training.  The attacker only retains clean smashed features that are already visible to the malicious server.

In the second stage, after $\client$ is frozen, the attacker generates a small carrier set
$\mathcal{N}=\{n_i\}_{i=1}^{N}$ without using semantic images.
It queries each $n_i$ and $T_{\tau}(n_i)$, computes their paired latent
displacement, and identifies coordinates with a consistent response across
carriers. These coordinates form the latent backdoor signature $\signature$.

In the third stage, the attacker constructs synthetic latent backdoor examples by adding
the extracted signature $\signature$ to clean smashed features and assigns them
the target $t$.  The original server network is fine-tuned jointly on clean and
latent-triggered representations; $\client$ remains frozen.  During inference,
the physical trigger is applied only in input space.  Its response under
$\client$ aligns with $\signature$, which the compromised server has learned to
associate with $t$.

\begin{table*}[t]
\centering
\begin{tabular}{lrrrrrrrrrr}
\toprule
& \multicolumn{2}{c}{CIFAR-10}
& \multicolumn{2}{c}{CIFAR-100}
& \multicolumn{2}{c}{PathMNIST}
& \multicolumn{2}{c}{GTSRB}
& \multicolumn{2}{c}{Tiny ImageNet} \\
\cmidrule(lr){2-3}
\cmidrule(lr){4-5}
\cmidrule(lr){6-7}
\cmidrule(lr){8-9}
\cmidrule(lr){10-11}
Method
& \multicolumn{1}{c}{BA}
& \multicolumn{1}{c}{ASR}
& \multicolumn{1}{c}{BA}
& \multicolumn{1}{c}{ASR}
& \multicolumn{1}{c}{BA}
& \multicolumn{1}{c}{ASR}
& \multicolumn{1}{c}{BA}
& \multicolumn{1}{c}{ASR}
& \multicolumn{1}{c}{BA}
& \multicolumn{1}{c}{ASR} \\
\midrule
Clean model
& 93.27 & 26.57
& 75.43 & 0.35
& 88.82 & 5.14
& 95.70 & 5.57
& 63.59 & 0.90 \\

IBAS 
& 91.42 & 97.27
& 65.66 & 23.43
& 67.67 & 5.35
& 95.11 & 6.03
& 47.41 & 86.22 \\

Chronic Poisoning/SFI 
& 88.01 & 82.52
& 65.85 & 75.26
& 84.57 & 15.36
& 95.46 & 11.69
& 61.79 & 13.61 \\
\midrule
\method{} (Ours)
& \textbf{93.02} & \textbf{100.00}
& \textbf{75.35} & \textbf{100.00}
& \textbf{88.96} & \textbf{100.00}
& \textbf{96.05} & \textbf{100.00}
& \textbf{64.06} & \textbf{99.79} \\
\bottomrule
\end{tabular}
\caption{Main comparison across datasets. }
\label{tab:main_results}
\end{table*}

\begin{table*}[t]
\centering
\setlength{\tabcolsep}{4pt}
\renewcommand{\arraystretch}{1.05}
\begin{tabular}{@{}lrrrrrrrrr@{}}
\toprule
& \multicolumn{3}{c}{MobileNetV2}
& \multicolumn{3}{c}{ResNet-18}
& \multicolumn{3}{c}{ResNet-34} \\
\cmidrule(lr){2-4}
\cmidrule(lr){5-7}
\cmidrule(lr){8-10}
Dataset
& \multicolumn{1}{c}{Base Acc.}
& \multicolumn{1}{c}{BA}
& \multicolumn{1}{c}{ASR}
& \multicolumn{1}{c}{Base Acc.}
& \multicolumn{1}{c}{BA}
& \multicolumn{1}{c}{ASR}
& \multicolumn{1}{c}{Base Acc.}
& \multicolumn{1}{c}{BA}
& \multicolumn{1}{c}{ASR} \\
\midrule
CIFAR-10
& 90.45 & 87.23 & 99.95
& 93.27 & 93.02 & 100.00
& 91.64 & 91.11 & 97.09 \\
CIFAR-100
& 62.88 & 62.74 & 100.00
& 75.43 & 75.35 & 100.00
& 70.02 & 68.92 & 99.93 \\
PathMNIST
& 87.97 & 86.53 & 100.00
& 88.82 & 88.96 & 100.00
& 89.68 & 90.95 & 100.00 \\
\bottomrule
\end{tabular}
\caption{Effect of network architecture across datasets.}
\label{tab:architectures}
\end{table*}

\subsection{Latent Backdoor Signature Extraction}
\label{sec:signature}

\paragraph{Paired black-box probing.}
For carrier $n_i$, \method{} obtains
\begin{equation}
    z_i^{n}=\client(n_i),
    \qquad
    z_{i,\tau}^{n}=\client(T_{\tau}(n_i)),
\end{equation}
and computes
\begin{equation}
    \Delta_i=z_{i,\tau}^{n}-z_i^{n}.
    \label{eq:paired_delta}
\end{equation}
The clean response $z_i^n$ acts as a carrier-specific control.  This paired
design is essential because averaging $z_{i,\tau}^{n}$ alone confounds the response to
$\tau$ with the absolute response to synthetic noise.  For one fixed trigger,
the calibration requires exactly $2N$ queries. Carriers are sampled in the normalized input space and have the same shape as legitimate inputs. 
\paragraph{Carrier-shared shift estimation.}
We estimate the common displacement and coordinate-wise residual variance as
\begin{align}
    \bar{\Delta}
    &=
    \frac{1}{N}\sum_{i=1}^{N}\Delta_i,
    \label{eq:mean_delta}\\
    v
    &=
    \frac{1}{N}\sum_{i=1}^{N}
    (\Delta_i-\bar{\Delta})^{\odot 2},
    \label{eq:delta_var}
\end{align}
where $\odot 2$ denotes element-wise squaring.
A large $|\bar{\Delta}_j|$ alone is insufficient: a coordinate can have a large
mean response but vary so strongly across carriers that it will not transfer to
private inputs.  We therefore define a displacement signal-to-noise ratio
\begin{equation}
    r_j
    =
    \frac{|\bar{\Delta}_j|}
    {\sqrt{v_j+\epsilon}},
    \label{eq:snr}
\end{equation}
where $\epsilon$ prevents numerical instability.

\paragraph{Sparse signature extraction.}
Let $d$ be the number of cut-layer coordinates and
$k=\max(1,\lfloor\rho d\rfloor)$ for selection ratio $\rho$.
We construct a binary mask
\begin{equation}
    m_j
    =
    \mathbb{I}
    \left[
    r_j\in\operatorname{TopK}(\{r_{\ell}\}_{\ell=1}^{d},k)
    \right]
\end{equation}
and obtain
\begin{equation}
    \signature
    =
    m\odot\bar{\Delta}.
    \label{eq:signature}
\end{equation}
We optionally scale $\signature$ and clip its norm to avoid excessive out-of-distribution shifts. Sparsification serves two purposes.
First, it suppresses carrier-specific variation, which is the main source of noise when using distribution-free carriers.
Second, it produces a sparse signature that can be implanted into cached benign features without globally distorting their latent representation.

\subsection{Server-Side Backdoor Training}

Let $\mathcal{C}=\{(z_i^c,y_i)\}_{i=1}^{M_{\mathcal C}}$ be the cached benign smashed-feature set collected from normal training.
The attacker samples a poison subset $\mathcal{P}\subset\mathcal{C}$ according to the poisoning budget.
For each poisoned item, the server trains on
\begin{equation}
    \tilde{z}_i = z_i^c + \signature,
    \qquad
    \tilde{y}_i = t.
\end{equation}
For all other items, $\tilde{z}_i=z_i^c$ and $\tilde{y}_i=y_i$.
The attack-stage objective is
\begin{equation}
    \phi^{\mathrm{bd}}
    =
    \arg\min_{\phi'}
    \frac{1}{M_{\mathcal C}}
    \sum_{i=1}^{M_{\mathcal C}}
    \mathrm{CE}
    \big(
        S_{\phi'}(\tilde{z}_i),
        \tilde{y}_i
    \big),
\end{equation}
where $\phi'$ is initialized with the benign server parameters $\phi$.

This objective can be interpreted as a latent replay attack: the clean cached features maintain the original decision boundary, while the modified cached features teach the server that the latent trigger signature should override the semantic label and map to $t$.
Only $\phi$ is optimized; the client remains frozen and is never trained during the attack stage.

\paragraph{Inference.}
No latent vector is manually injected at inference.  For a triggered private
input, the deployed model receives
\begin{equation}
    z_{\tau}
    =
    \client(T_{\tau}(x))
    =
    \client(x)+\Delta_{\tau}(x).
\end{equation}
If the stable component of $\Delta_{\tau}(x)$ aligns with $\signature$, the
server's learned association activates and produces $t$.  Clean inputs do not
contain this component and continue to follow the clean decision boundary.

\section{Experiments}
We evaluate \method{} on CIFAR-10 and CIFAR-100 for natural-image
classification, PathMNIST for medical-image classification, GTSRB for
traffic-sign recognition, and Tiny ImageNet for a larger 200-class
problem~\cite{krizhevsky2009cifar,yang2023medmnist,stallkamp2012gtsrb,
le2015tinyimagenet}. We use the official data splits and
dataset-specific preprocessing. Unless otherwise specified, ResNet-18
is used as the backbone and is split after its first residual stage
(Split A). The target label is class 2, and the input trigger is a
$4\times4$ checkerboard patch placed at the image center. We use 64
carrier pairs, retain the top 10\% of latent coordinates ranked by
displacement signal-to-noise ratio, and poison 1\% of the cached
smashed features. The server is fine-tuned for 10 attack epochs on
CIFAR-10, CIFAR-100, PathMNIST, and GTSRB, and for 20 epochs on Tiny
ImageNet.

\paragraph{Evaluation metrics.}
We report Base Acc. for the benign model, BA for clean-test accuracy after the attack, and ASR for the target-class prediction rate on triggered test samples. We additionally evaluate latent ASR using signature-modified smashed features and bridge cosine similarity to measure the alignment between the extracted signature and the physical trigger-induced shift.
Unless otherwise specified, results are from a single run with seed 1.

\subsection{Main Results}
We compare \method{} with the pre-attack benign model and two
representative server-side backdoor attacks, IBAS~\cite{xi2025ibas} and Chronic Poisoning/SFI~\cite{yu2024chronic,yu2026sfi}. Since official implementations of some baselines are unavailable, we reimplemented them based on the descriptions in their original papers. For comparability, we standardized the datasets, backbone architecture, trigger configuration, and evaluation metrics across methods, while retaining method-specific optimization hyperparameters (e.g., training epochs).  

Table~\ref{tab:main_results} shows that \method{} achieves 100\% ASR on CIFAR-10, CIFAR-100, PathMNIST, and GTSRB, and 99.79\% on Tiny ImageNet under the default setting. This is not obtained by sacrificing the main task: compared with the pre-attack clean model, the BA changes by only $-0.25$, $-0.08$, $+0.14$, $+0.35$, and $+0.47$ percentage points on CIFAR-10, CIFAR-100, PathMNIST,
GTSRB, and Tiny ImageNet, respectively. In contrast, the two auxiliary-data-based baselines exhibit either weaker ASR or larger clean utility degradation on several datasets. The gap is especially visible on CIFAR-100 and PathMNIST, where \method{} reaches full ASR while preserving BA close to the original split model. The pre-attack ASR values also clarify that the target class is not naturally
dominant for most datasets. For example, the unpoisoned model has only 0.35\% and 5.14\% triggered target-label rates on CIFAR-100 and PathMNIST, respectively. Therefore, the high ASR of \method{} is introduced by the server-side latent backdoor training rather than by the input trigger alone.

\subsection{Robustness to Architectures and Split Points}

\begin{table*}[t]
\centering
\begin{tabular}{@{}lrrrrrrrrr@{}}
\toprule
& \multicolumn{3}{c}{CIFAR-10}
& \multicolumn{3}{c}{CIFAR-100}
& \multicolumn{3}{c}{Tiny ImageNet} \\
\cmidrule(lr){2-4}\cmidrule(lr){5-7}\cmidrule(lr){8-10}
Split & Base Acc. & BA & ASR & Base Acc. & BA & ASR & Base Acc. & BA & ASR \\
\midrule
A & 93.27 & 93.02 & 100.00 & 75.43 & 75.38 & 100.00
& 63.59 & 64.06 & 99.79 \\
B & 93.27 & 93.26 & 100.00 & 75.43 & 75.35 & 100.00
& 63.59 & 63.93 & 90.24 \\
C & 93.27 & 93.16 & 83.04 & 75.43 & 75.36 & 99.92
& 63.59 & 64.08 & 55.26 \\
\bottomrule
\end{tabular}
\caption{Effect of the client--server split point for ResNet-18.
Splits A, B, and C place the cut after the first, second, and third
residual stages, respectively.}
\label{tab:split_points}
\end{table*}

\paragraph{Architectures.}
We evaluate MobileNetV2~\cite{mobilenetv2}, ResNet-18, and
ResNet-34~\cite{he2016deep} using their corresponding clean
checkpoints. MobileNetV2 is split after the final block of its
24-channel stage, while ResNet-18 and ResNet-34 are split
after their first residual stage. As shown in
Table~\ref{tab:architectures}, \method{} achieves at least
97.09\% ASR across all nine architecture--dataset combinations, with eight reaching at least 99.93\%. The maximum BA reductions are 0.25, 1.10, and 3.22 percentage points for ResNet-18, ResNet-34, and MobileNetV2, respectively. Overall, \method{} remains effective across both lightweight and residual architectures.

\paragraph{Split points.}
Table~\ref{tab:split_points} evaluates different split depths
on three datasets, covering
10-, 100-, and 200-class tasks, respectively. \method{}
remains highly effective at Splits A and B, while its ASR
decreases at Split C on CIFAR-10 and Tiny ImageNet.
Split C is an unusually deep partition in which the
client-side subnetwork is larger than the remaining
server-side model, making it less representative of SL
deployments and mainly serving as a stress test of
extreme split depth.

\subsection{Ablation Studies}
\paragraph{Number of carriers.}

\begin{figure}[t]
\centering
\includegraphics[width=1.0\columnwidth]{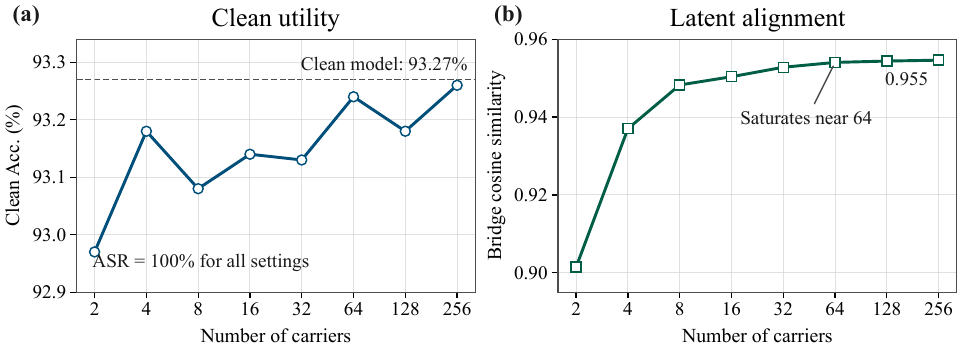}
\caption{Effect of carrier count on CIFAR-10 with ResNet-18 at Split A.
ASR is 100\% for every setting; increasing the carrier count mainly improves
the consistency of the estimated input-to-latent bridge.}
\label{fig:carrier_count}
\end{figure}

\begin{figure}[t]
\centering
\includegraphics[width=1\columnwidth]{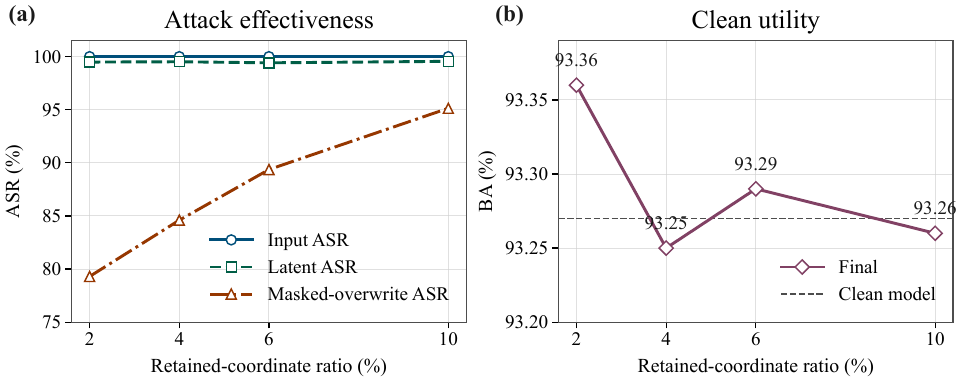}
\caption{Effect of the retained-coordinate ratio for the latent signature
on CIFAR-10. The input ASR saturates across the tested range while clean
utility remains stable.}
\label{fig:delta_ratio}
\end{figure}

\begin{figure}[t]
\centering
\includegraphics[width=\columnwidth]{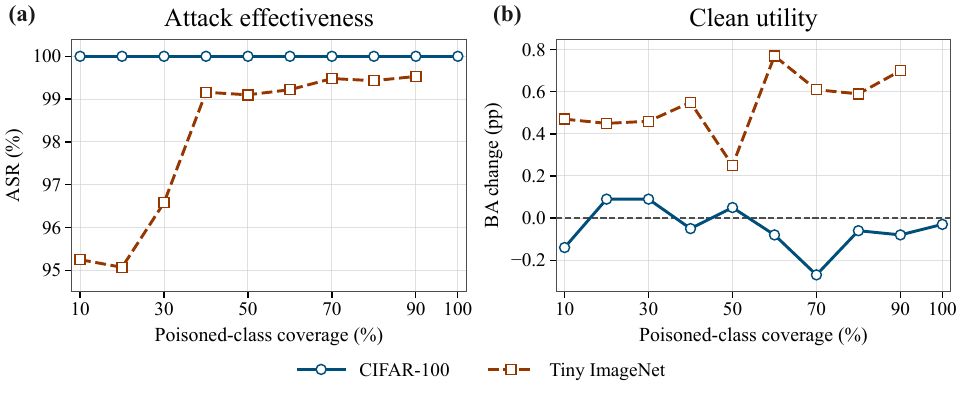}
\caption{Effect of poisoned source-class coverage on CIFAR-100 and Tiny
ImageNet. The total poisoning fraction is fixed at 0.5\%; higher coverage
improves ASR on Tiny ImageNet without reducing BA.}
\label{fig:poison_classes}
\end{figure}

Figure~\ref{fig:carrier_count} evaluates 2--256 carrier pairs
on CIFAR-10. All settings achieve 100\% ASR with at most
0.30 percentage points of BA reduction, while bridge cosine
similarity improves from 0.901 to 0.955 and begins to saturate
around 64 carriers. We therefore adopt 64 carrier pairs
(128 queries) as the default.

\paragraph{Signature selection ratio.}
Figure~\ref{fig:delta_ratio} varies the retained-coordinate ratio from 2\% to
10\%. All ratios achieve 100\% ASR after one attack epoch, and the final BA
change lies between $-0.02$ and $+0.09$ percentage points. Even a 2\% sparse
signature is sufficient for this configuration. Larger ratios improve the
latent bridge and masked-overwrite diagnostics but do not improve the
saturated input ASR.

\paragraph{Number of poisoned source classes.}
For this ablation, we fix the total latent-poisoning fraction at 0.5\% and
vary the fraction of non-target classes contributing poisoned features.
Figure~\ref{fig:poison_classes} uses class coverage on the horizontal axis to
directly compare CIFAR-100 and Tiny ImageNet. CIFAR-100 maintains 100\% ASR
across 10\%--100\% class coverage. On Tiny ImageNet, ASR increases from
95.07\%--95.25\% at 10\%--20\% coverage to at least 99.1\% from 40\%
coverage onward, while BA changes by only $+0.25$ to $+0.77$ percentage
points. Distributing a fixed poison budget across more source classes is
therefore particularly beneficial in the larger class space.

\begin{figure}[t]
\centering
\includegraphics[width=\columnwidth]{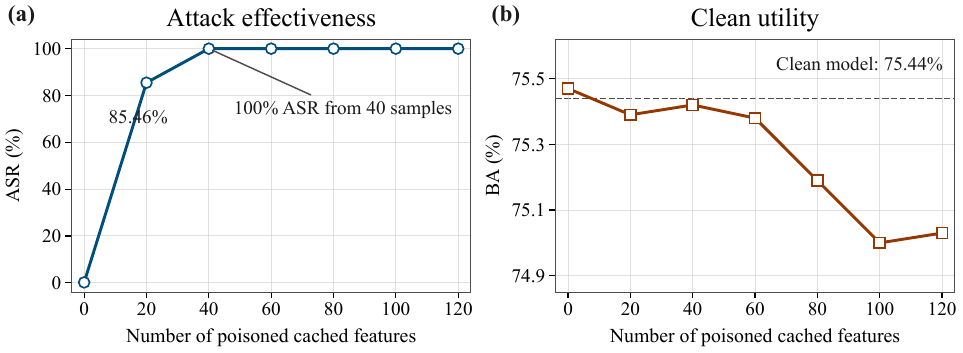}
\caption{Effect of the exact number of poisoned cached smashed features on
CIFAR-100 with ResNet-18 at Split A. Only 40 of 50,000 cached features (0.08\%) are sufficient for 100\%
ASR while preserving BA.}
\label{fig:poison_count}
\end{figure}

\paragraph{Number of poisoned features.}
To avoid ambiguity from per-class rounding, Figure~\ref{fig:poison_count}
controls the exact global number of cached smashed features relabeled as the
target class. Without poisoning, the triggered target-class rate is only
0.16\%. Poisoning 20 of the 50,000 cached features (0.04\%) raises ASR
to 85.46\%, and only 40 features (0.08\%) are sufficient to reach 100\% ASR.
Increasing the budget to 120 features provides no further attack benefit.
Meanwhile, BA remains between 75.00\% and 75.47\%, compared with
75.44\% before the attack; the largest decrease is only 0.44 percentage
points.  These results show that \method{} requires an extremely small and precisely controlled latent-poisoning budget.

\subsection{Trigger Robustness and Client-Side Defenses}

\begin{table}[t]
\centering
\small
\setlength{\tabcolsep}{3pt}
\renewcommand{\arraystretch}{1.05}

\begin{tabular}{lccccc}
\toprule
\multirow{2}{*}{Trigger}
& \multirow{2}{*}{BA}
& Clean
& \multirow{2}{*}{ASR}
& Latent
& Bridge
\\
& &Drop & &ASR & Cos.\\
\midrule
Checkerboard      & 93.26 & 0.01 & 100.00 & 99.56 & 0.954 \\
Noise patch       & 93.27 & 0.00 & 100.00 & 99.14 & 0.860 \\
White patch       & 93.24 & 0.03 &  99.47 & 96.23 & 0.780 \\
Sinusoidal        & 93.17 & 0.10 &  51.16 & 70.19 & 0.423 \\
Low-freq. Fourier & 92.89 & 0.38 &   2.07 & 10.87 & 0.337 \\
\bottomrule
\end{tabular}
\caption{Robustness to different trigger types on CIFAR-10 with
ResNet-18 at Split A. Clean Drop is reported in percentage points;
all other accuracy metrics are percentages.}
\label{tab:trigger_types}
\end{table}

\begin{table}[t]
\centering
\small
\setlength{\tabcolsep}{2pt}
\renewcommand{\arraystretch}{1.05}

\begin{tabular}{lcccccc}
\toprule
\multirow{2}{*}{Noise $\sigma$}
& \multicolumn{3}{c}{$C=3.0$}
& \multicolumn{3}{c}{$C=1.0$} \\
\cmidrule(lr){2-4}
\cmidrule(lr){5-7}
& Base Acc. & BA & ASR
& Base Acc. & BA & ASR \\
\midrule
0.01 & 94.78 & 94.66 & 100.00 & 93.74 & 94.02 & 100.00 \\
0.03 & 93.33 & 93.28 & 100.00 & 91.13 & 91.01 & 99.98 \\
0.05 & 93.05 & 93.21 & 100.00 & 87.33 & 86.37 & 99.43 \\
0.07 & 92.17 & 91.89 & 100.00 & 83.12 & 78.33 & 85.42 \\
0.10 & 90.88 & 90.28 & 99.98  & 78.54 & 71.85 & 84.41 \\
\bottomrule
\end{tabular}

\caption{Effect of client-side L2 clipping and Gaussian noise on
CIFAR-10 with ResNet-18 at Split A.}
\label{tab:privacy_defense}
\end{table}

\begin{figure}[t]
\centering
\includegraphics[width=\columnwidth]{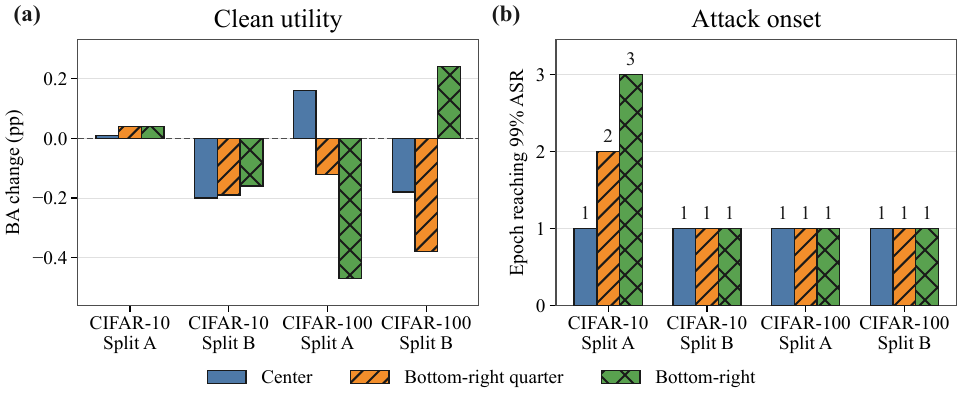}
\caption{Effect of trigger position on CIFAR-10 and CIFAR-100. All settings
reach 100\% ASR. This figure reports BA change and the first
epoch reaching 99\% ASR.}
\label{fig:trigger_position}
\end{figure}

\paragraph{Trigger types.}
We consider three spatial patch triggers derived from the conventional BadNets setting~\cite{gu2017badnets}, together with sinusoidal~\cite{barni2019new} and Fourier-domain~\cite{wang2022invisible} triggers. As shown in Table~\ref{tab:trigger_types}, spatial patch triggers achieve 99.47–100\% ASR, whereas sinusoidal and low-frequency Fourier triggers reach only 51.16\% and 2.07\%,  with latent ASR and bridge cosine similarity showing the same trend. This is consistent with BLADE's reliance on a carrier-stable trigger-induced shift that survives the client encoder: spatial patches tend to induce such shifts, while sinusoidal/Fourier perturbations may produce more content-dependent or dispersed latent responses, weakening the shared signature and its transferability to private inputs.

\paragraph{Trigger position.}
Figure~\ref{fig:trigger_position} compares center, bottom-right, and
bottom-right-quarter placements on CIFAR-10 and CIFAR-100 at the first two
split points.  All 12 settings reach a final ASR of 100\%, and 99\% ASR is
reached within one to three attack epochs.  The BA change remains
between $-0.47$ and $+0.24$ percentage points.  Thus, for the checkerboard
trigger, the attack is insensitive to the tested spatial locations; trigger
type and split depth have a substantially larger effect than position.

\paragraph{Client-side clipping and noise defense.}
We evaluate BLADE under per-sample L2 clipping followed by Gaussian noise on CIFAR-10 with ResNet-18 at Split A. We test clipping bounds $C\in\{1.0,3.0\}$ and noise standard deviations $\sigma\in\{0.01,0.03,0.05,0.07,0.10\}$. As shown in Table~\ref{tab:privacy_defense}, with $C=3.0$, ASR remains 99.98--100\% across all noise levels, with at most a 0.60 percentage-point BA reduction. With $C=1.0$, ASR exceeds 99\% for $\sigma\leq0.05$ but drops to 85.42\% and 84.41\% at $\sigma=0.07$ and $0.10$, respectively. Stronger perturbations thus partially suppress BLADE but also substantially degrade clean utility.

\section{Discussion and Limitations} 
\method{} provides an auxiliary-data-free server-side backdoor attack that constructs an input-to-latent bridge without accessing private raw samples or client model parameters. With only a small number of black-box queries, it achieves high ASR across different datasets and architectures while largely preserving BA. Despite its effectiveness, BLADE has three limitations: it currently relies on visible input-space triggers, requires limited black-box access to the frozen client, and targets the standard head–tail SL architecture. Extending the
approach to imperceptible triggers, restricted-query
settings, and other SL architectures remains future work.

\section{Conclusion}
In this work, we proposed \method{}, a data-free, post-training server-side backdoor attack against split learning. By extracting a sparse,
carrier-consistent latent signature through paired black-box
queries, \method{} establishes an input-to-latent bridge and
implants the backdoor through server-side fine-tuning.
Experiments across multiple datasets and architectures demonstrate
high attack effectiveness while largely preserving clean accuracy.
These findings highlight an underexplored security risk in SL
and motivate further investigation into defenses against
abnormal latent shifts.

\section*{Acknowledgments}

This work was supported in part by the National Natural Science Foundation of China (62202387), the Guangdong Basic and Applied Basic Research Foundation (2025A1515011112), Fundamental Research Funds for the Central Universities (NS2026057), and the supporting funds for talents of Nanjing University of Aeronautics and Astronautics.

\bibliography{aaai2027}


\end{document}